\documentclass[%
reprint,
superscriptaddress,
amsmath,amssymb,
aps,
]{revtex4-2}

\usepackage{amsmath,amssymb}
\usepackage{graphicx}
\usepackage{dcolumn}
\usepackage{bm}

\usepackage{color}
\usepackage{ulem}
\usepackage{mathrsfs}

\begin{document}
\preprint{APS/123-QED}

\newcommand\NEEL{\affiliation{Univ. Grenoble Alpes, CNRS, Grenoble INP, Institut Néel, ``Nanophysique et semiconducteurs” group, F-38000 Grenoble, France}}

\newcommand\CEA{\affiliation{Univ. Grenoble Alpes, CEA, Grenoble INP, IRIG, PHELIQS, ``Nanophysique et semiconducteurs” group, F-38000 Grenoble, France}}

\title{Pulsed optical gating of a semiconductor quantum dot}  

\author{Maxime Gaignard}
\CEA

\author{Luca Enea Nugnes}
\NEEL

\author{Jean-Michel G\'{e}rard}
\CEA

\author{Jean-Philippe Poizat}
\NEEL

\author{Julien Claudon}
\CEA

\author{Lorenzo De Santis}
\email{lorenzo.de-santis@neel.cnrs.fr}
\NEEL

\date{\today}


\begin{abstract}
Controlling the charge state of an individual quantum dot (QD) is essential for realizing bright and coherent single-photon sources. This usually relies on electrical gating, which requires complex device architectures, or on continuous-wave (cw) optical gating, which leads to a continuous background photon emission. Here we stabilize the charge state of a single QD all-optically using pulsed non-resonant excitation in the wetting layer. We show that the QD can be initialized in a charged state that remains stable on a microsecond timescale. By combining this pulsed optical gating technique with phonon-assisted quasi-resonant excitation, we demonstrate the generation of single photons free from the gate-induced background, and a two-fold improvement of the two-photon interference visibility compared to cw optical gating. Our results open a route to charge control in QD devices based on non-electrically-gated photonic structures.
\end{abstract}

\maketitle

Embedding a single quantum emitter, such as a semiconductor quantum dot (QD) or a color center, in a tailored photonic structure has proven to be an excellent strategy to realize bright sources of single, indistinguishable photons \cite{Wang_NatMat_25,Senellart_NatNano_17,Aharonovich_NatPhot_16}. The optical properties of these sources, however, strongly depend on the charge configuration of the emitter and its environment, which must therefore be precisely controlled. In QD devices, this is usually achieved with a diode structure that controls the charge state of the emitter and stabilizes its electrostatic environment \cite{Warburton2013,Kuhlmann_NatPhys_13}. Yet the doped layers and contacts of a diode also constrain the geometry of the photonic structure and can add optical and mechanical losses \cite{Najer2021,Rickert2023,Wijitpatima2024}. This is particularly detrimental for free-standing structures such as nanowires \cite{Claudon_NatPhot_10}, nanoposts \cite{Kotal_APL_21} or suspended membranes and beams \cite{Lobl2017}, as used in hybrid optomechanics \cite{Yeo_NatNano_14,Munsch_NatComm_17,Spinnler_PRAppl_24}.
A practical alternative to a diode structure is to use a weak continuous-wave (cw) above-bandgap excitation. 
This laser creates charge carriers that can effectively stabilize the charge configuration of the QD and its neighboring charge traps.
This ``optical gating'' has proven to be a powerful approach to enable resonant excitation and to reduce 
the blinking behavior of QD-based devices \cite{Nguyen_PRL_12, Nguyen_PRB_13, Gazzano2018, Jahn_PRB_15}.
Its counterpart is a continuous perturbation of the QD environment, and the generation of a continuous flux of parasitic photons that are a hindrance to the realization of quantum protocols~\cite{Gaignard_APL_Quantum}.

\begin{figure}[b]
    \centering
    \includegraphics[width=\linewidth]{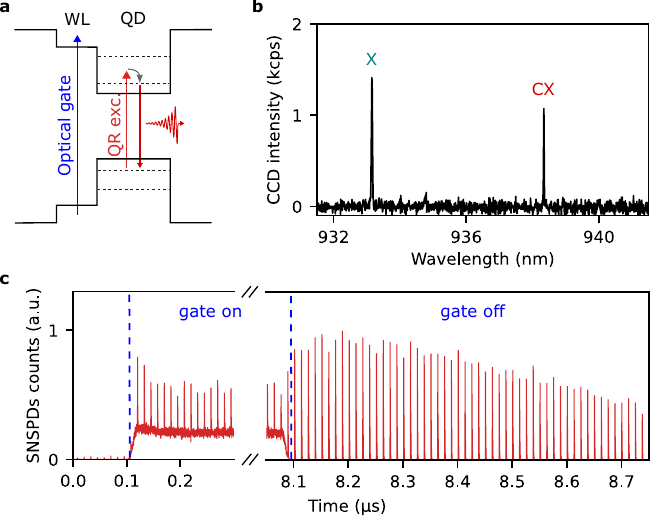}
    \caption{\textbf{Optical gate effect.} (a) Quasi-resonant phonon-assisted excitation with an optical gate. (b) Low-power PL spectrum of the studied nanopost under non-resonant excitation, showing a neutral exciton (X) and a trion (CX) emission line. (c)~Time-resolved PL of the trion under QR excitation with a cw optical gate switched on for $8\,\mu s$. After turning off the gate, the QR excitation remains possible for an extended time period.}
    \label{Figure1}
\end{figure}

In this Letter, we overcome this challenge by switching the optical gate from the cw to the pulsed regime. Using a modulated optical gate together with pulsed quasi-resonant excitation, we first investigate the charge dynamics of the QD. We show that the charge prepared by the gate survives for tens of microseconds in the dark or for tens to thousands of excitation pulses under illumination, depending on the excitation power, much longer than the laser-induced perturbation of the charge environment. We then temporally separate the gate from the excitation by interleaving picosecond non-resonant gate pulses with the quasi-resonant excitation pulses. This allows us to tune the brightness of the source, by preparing the QD charge state of interest with a probability of up to $75\%$, while preserving a high single-photon purity of $g^{(2)}(0)<0.03$ independently of the optical gate power. Finally, we perform two-photon quantum interference experiments on a QD embedded in a nanopost optical cavity and demonstrate a more than twofold improvement of the interference visibility, from 0.25 to 0.59, by controlling the duty cycle of the pulsed optical gate.


\textit{Device and experimental setup}---The sample studied in this work consists of self-assembled indium arsenide QDs embedded into gallium arsenide nanopost cavities~\cite{Kotal_APL_21}. The nanopost cavity provides a broadband Purcell enhancement via a Fabry-Pérot mode that resonates around 930 nm with a full-width at half-maximum of 30 nm. On resonance, the spontaneous emission of an on-axis emitter is Purcell-accelerated by a factor as large as $6.3$~\cite{Jacobsen_Nanoscale_23}.
The experiments are performed in a micro-photoluminescence setup, where the sample is cooled to 3.7~K using a cold-finger cryostat.
In the following, we focus on the charged exciton state (trion) of an individual QD that emits at $938.1\:$nm (Fig.~\ref{Figure1}(b)). We implement a longitudinal-acoustic phonon-assisted excitation~\cite{Glassl_PRL_13, Ardelt_PRB_14, Quilter_PRL_15}, as schematized in Fig.~\ref{Figure1}(a), in which a Ti:sapphire excitation laser providing 18 ps long pulses is blue-detuned from the trion transition by $\sim 1.5\,\text{meV}$. This quasi-resonant (QR) excitation selectively probes the optical response of the trion state, while being insensitive to possible spectral diffusion of the transition. 
The photoluminescence is collected via a microscope objective and separated from the reflected laser light through a cross-polarization scheme. Finally, a monochromator coupled to a single-mode fiber is used to spectrally isolate the trion emission, which is then routed towards time-resolved experiments.
As previously observed on non-gated structures, a weak, auxiliary non-resonant (NR) excitation is needed to turn on the resonant---or quasi-resonant---excitation \cite{Nguyen_PRL_12, Jahn_PRB_15,White_PRA_2020}. This ``gating'' laser stabilizes both the electrostatic environment and the charge state of the emitter~\cite{Gaignard_ACSPhoto_2025}. 


\textit{Charge dynamics}---To investigate the dynamics of the optical gating effect, we combine the pulsed QR excitation with a modulated NR excitation and measure the time-resolved trion emission intensity. We employ an acousto-optic modulator to switch on the NR laser for a few microseconds, synchronously with the QR laser. QR excitation pulses probe the charge state of the dot: emission from the trion state can be observed only if the dot already hosts its resident charge.
The resulting signal is shown in Figure \ref{Figure1}(c). In the absence of the NR laser ($t<0.1\,\mu$s), almost no photoluminescence is produced by the QR excitation, indicating a low probability for the QD to be in the appropriate charge configuration. When the NR laser is turned on ($0.1<t<8.1\,\mu$s), a continuous emission excited by the NR laser itself appears while the pulsed emission triggered by the QR excitation becomes significant.
For a sufficiently high NR power, both signals reach their steady state within about 10 ns, limited by the rise time of the acousto-optic modulator.
When the NR laser is turned off ($t>8.1\,\mu$s), the continuous emission is immediately quenched, but the signal from the QR excitation instead follows a decay that occurs on the microsecond timescale.
The NR laser then not only acts as an on-off switch for the QR excitation, but also initializes a specific charge configuration in the QD which persists when the optical gate is turned off.

\begin{figure}
    \centering
    \includegraphics[width=\linewidth]{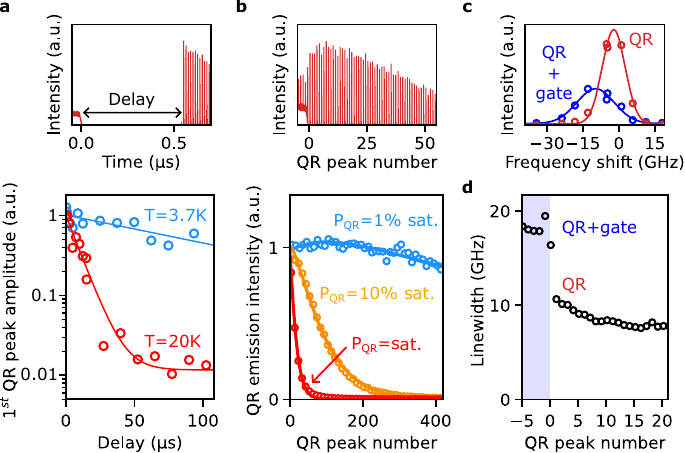}
    \caption{\textbf{Influence of laser illumination on the QD charge state.} (a) Top: sequence with a controllable delay between the optical gate and the QR excitation. Bottom: initial QR peak amplitude versus delay at $3.7\,\text{K}$ (blue circles) and $20\,\text{K}$ (red circles). Exponential fits (solid lines) give a lifetime of the resident charge of $121\pm35\,\mu\text{s}$ and $9.6\pm0.9\,\mu\text{s}$. (b) Top: time-resolved PL under QR excitation. Bottom: amplitude of the QR peaks after the gate is switched off for different QR powers. Solid lines are rate-equation fits giving the per-pulse charge loss probability $p_\mathrm{loss}$. (c) Emission spectra under QR excitation with the gate on and off. (d) Evolution of the emission linewidth when the gate is switched off.}
    \label{Figure2}
\end{figure}

We first measure how long this charge configuration survives in the dark, without laser illumination. To do so, we initialize the QD charge state with the modulated NR gate, and turn on the QR excitation after a controllable delay, as shown in the top panel of Fig. \ref{Figure2}(a). On the bottom panel of Fig. \ref{Figure2}(a) we plot the emission intensity from the QR excitation as a function of the delay. The signal, hence the probability that the QD hosts a resident charge, decays exponentially~\cite{SM}. At 3.7 K, the lifetime of the QD charge is $121\pm35\,\mu$s.
This time quickly decreases at higher temperature, reaching $9.6\pm0.9\,\mu$s at 20~K. In the dark, the lifetime of the charged QD is therefore dictated by a thermally activated escape, by tunneling through the confinement barrier or via a nearby trap \cite{Nowozin2009,Hauck2014,Nguyen_PRB_13}. At sufficiently low temperatures this escape is slow, and the charge state survives for tens of microseconds.

Under QR excitation, the charge state lifetime depends on the excitation power. Figure \ref{Figure2}(b) shows the amplitude of the QR emission as a function of the number of pulses after the gate is turned off, for different QR powers. At low powers, the charge hosted in the dot can sustain thousands of QR excitations (corresponding to tens of $\mu$s at $80\,$MHz repetition rate) before being ejected from the dot. As we increase the QR laser power, the probability that a pulse ejects the charge out of the dot increases as well, but the charge still sustains tens of QR excitations at saturation. This is much shorter than the measured lifetime in the dark, showing that the charge loss is mainly induced by the QR excitation.
To quantify this effect, we fit the data with a rate-equation model that reproduces the full time traces for 45 combinations of NR and QR powers, including those of Fig.~\ref{Figure2}(b)~\cite{SM}. The probability $p_\mathrm{loss}$ of losing the charge per QR pulse increases with power and saturates in the 5--8\% range at high power. This loss saturates like the QR-induced emission, suggesting that it follows the trion's excited state population. 
If the charge is lost through a non-radiative decay channel of the trion with rate $\gamma_\mathrm{loss}$, the per-pulse loss is $p_\mathrm{loss} = \eta_\mathrm{LA} \gamma_\mathrm{loss}/(\gamma_\mathrm{loss} + \Gamma)$, where $\Gamma=1/T_{1}=2.53~\text{ns}^{-1}$ is the radiative recombination rate and $\eta_\mathrm{LA}=0.69$ is the excitation efficiency inferred from the loss budget of our setup \cite{SM}. Our data then require $\gamma_\mathrm{loss} = 0.2$ to $0.33~\text{ns}^{-1}$.
A natural candidate is Auger recombination of the trion, in which the recombination energy ejects the resident charge~\cite{kurzmann_auger_2016}. The rate we extract, however, is about two orders of magnitude larger than the 1 to $3~\mu\text{s}^{-1}$ measured under cw resonant excitation in other self-assembled QDs~\cite{kurzmann_auger_2016, Lochner2020,Mannel2023,Rimek2026}.
The growth recipe used for this sample is expected to produce smaller dots~\cite{Marzin_PRL_94, Gerard_JCG_95} compared to the literature references, which may result in an increased Auger rate~\cite{Robel2009}.
Additionally, the intense, blue-detuned picosecond QR pulses may open other loss channels, such as photo-ionization of the resident charge. Since photo-induced charge effects are already observed under low-power cw resonant excitation~\cite{Gazzano2018,Huber2016,Kurzmann2016APL}, they are likely to contribute to the charge loss at our higher QR power. Such a contribution would add to $p_\mathrm{loss}$, hence the values of $\gamma_\mathrm{loss}$ extracted above are an upper bound on the Auger rate.
Future work, combining structural characterization of the dots with a comparison of excitation schemes, should help discriminate between the different contributions to this loss.

We also investigate the impact of the NR gate laser on the QD emission spectrum. By repeating the optical gating time-resolved measurement as a function of the detection wavelength, we can reconstruct the temporal evolution of the emission spectrum under QR excitation with the gate on and just after its switch-off (see Fig. 2(c,d)). With the gate on, the trion line is red-shifted by 6.5~GHz, and shows a Gaussian linewidth broadened to 18~GHz (deconvolved FWHM~\cite{SM}). 
After the switch-off, the transition recovers more than 80\% of its shift and narrows to about 11~GHz within a single QR excitation cycle, hence in less than 12.5 ns. It then reaches its unperturbed width of 7.5~GHz with a time constant of about 70~ns.
This is consistent with a Stark shift and additional charge noise from the carriers created by the gate around the QD \cite{Houel2012,Merkel2017}. The fast step suggests that the free carriers disappear within nanoseconds, and the slow tail suggests the release of charges captured in nearby traps.
The optical gate thus prepares a QD charge state that lives for microseconds, while its perturbation of the environment largely disappears within one QR cycle. This enables the picosecond pulsed gating scheme presented in the following.


\begin{figure}
    \centering
    \includegraphics[width=\linewidth]{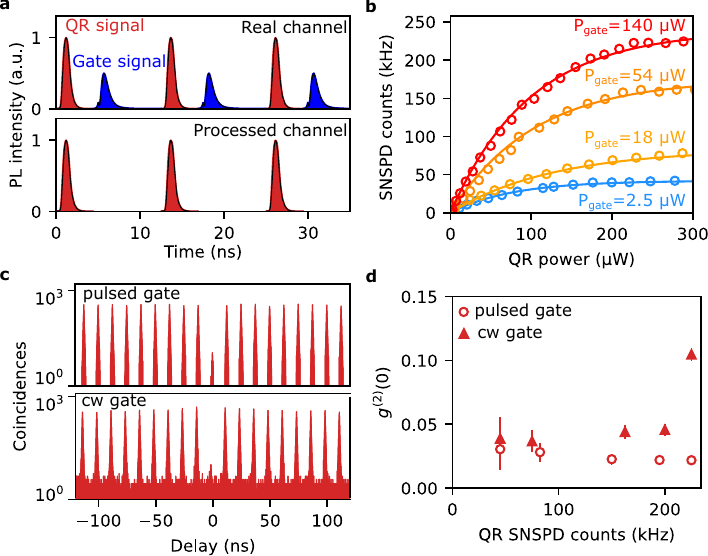}
    \caption{\textbf{Pulsed gating and single photon purity.} (a) Top: gate pulses interleaved with QR excitation pulses. Bottom: temporal filtering suppresses the photons emitted by the gate pulse. (b) QR saturation curves for different pulsed optical gate powers (lines: guides to the eye). (c) Coincidence histogram with a pulsed (top) and a continuous-wave (bottom) optical gate. In both cases, the QR excitation is at saturation and the total count rate is $80\:$kHz. (d) $g^{(2)}(0)$ obtained by integration of the coincidences over the $\pm 1.5\:$ns delay window as a function of the QR-induced emission, for a cw (triangles) and for a pulsed (circles) optical gate. In all cases, the QR excitation is at saturation.}
    \label{Figure3}
\end{figure}

\begin{figure*}
    \centering
    \includegraphics[width=\linewidth]{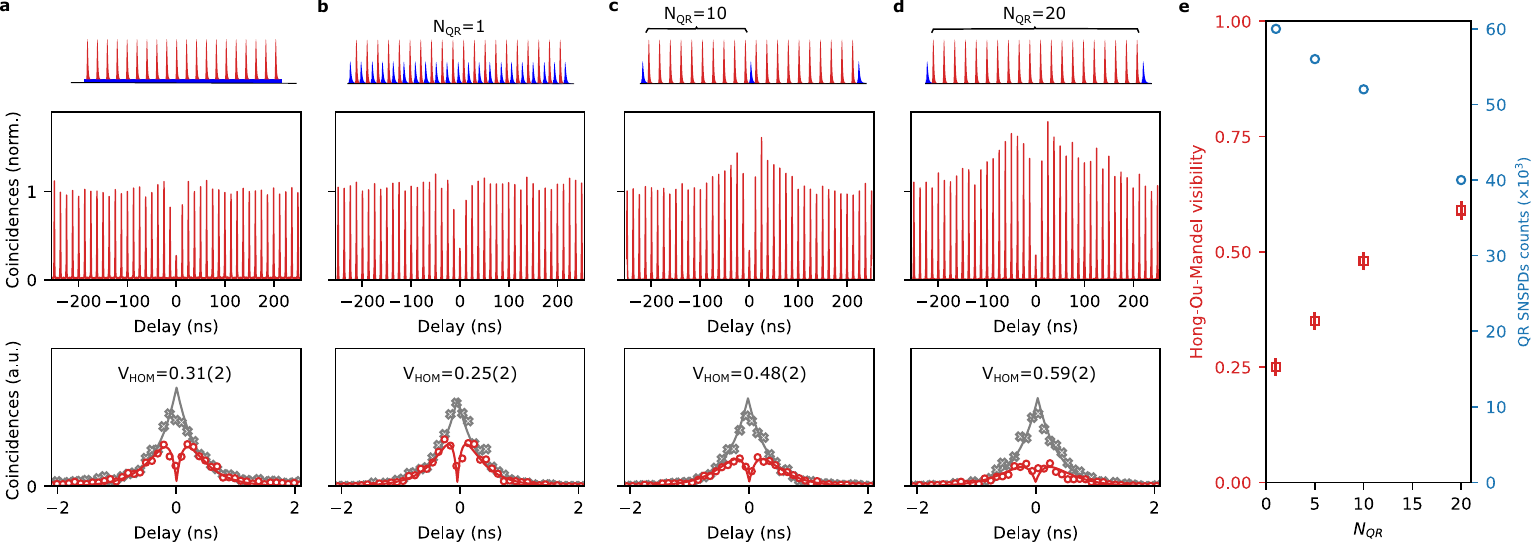}
    \caption{\textbf{Two-photon interference.} (a-d) Top: Schematics of the excitation pulse sequence. The optical gate is shown in blue and the QR excitation in red. Center: HOM histograms. Bottom: zero-delay coincidence peak for parallel (red) and orthogonal (grey) polarizations in the interferometer arms. (e) HOM visibility and measured count rate per detector, as a function of the number of QR excitations between the optical gate pulses.}
    \label{Figure4}
\end{figure*}

\textit{Pulsed optical gating}---
Having understood the effect of the NR laser on the QD charge dynamics, we now replace the modulated NR laser with a pulsed NR laser producing $70$ ps long pulses, that can be synchronized and interleaved with the QR laser pulses (Fig. \ref{Figure3}(a), top).
The collected signal is then temporally filtered by our time-tagging electronics live during the measurements to isolate the signal arising from the QR excitation of the QD (Fig. \ref{Figure3}(a), bottom).
This allows us to initialize the desired charge configuration before each QR excitation pulse, while separating the triggered single-photon emission from the background fluorescence caused by the gate.

To confirm that the trion emission is efficiently prepared and isolated, we measure both the saturation curve and the second-order correlation function of the collected signal.
The saturation curves under QR excitation for different optical gate powers are shown in Figure \ref{Figure3}(b).
The data show that we can control the efficiency of the QR excitation by increasing the intensity of the NR gate pulse, reaching a first-lens brightness of up to 21\%.
A similar increase is observed in the case of a cw gate \cite{Gaignard_APL_Quantum}, but its continuous background quickly contaminates the single-photon emission.
A typical autocorrelation measurement of the emission is shown in Figure \ref{Figure3}(c), using the pulsed gate technique (top panel) and using the cw gate technique (bottom panel).
The absence of bunching on the side peaks shows that the pulsed gate removes any blinking effect at timescales longer than one gate period.
We plot in Figure \ref{Figure3}(d) the single-photon purity as a function of the trion emission intensity, obtained through temporal integration of the coincidence counts on $\pm1.5\:$ns windows.
In the low gate power regime, both methods yield excellent single-photon purity, with typical $g^{(2)}(0)$ below 0.03. When we improve the brightness of the source by increasing the gate power, the two methods strongly differ. In the case of the cw gate, a significant deterioration of the single-photon purity is observed, as increasingly more background photons are detected in the selected temporal window. In the case of the pulsed gate, on the contrary, the brightness can be maximized at no cost to the emission purity, owing to the temporal separability between the QR signal and the background emission induced by the optical gate.


\textit{Photon indistinguishability}---We finally demonstrate that this method can be used to significantly increase the coherence of the single photons emitted by our QD. We measure the indistinguishability of two photons separated by $12.5\,\text{ns}$, using a Hong-Ou-Mandel (HOM) experiment~\cite{Santori_Nature_02}.
In Fig. \ref{Figure4}(a), we show the HOM histogram when the gate is in the cw regime. The comparison between the zero-delay peak area when the two photons are in orthogonal and parallel polarizations yields a modest two-photon interference visibility of $V_\text{HOM}=0.31\pm0.02$.
In Fig. \ref{Figure4}(b,c,d), we show the HOM histograms obtained using a pulsed gate with repetition rate of 80, 8 and 4 MHz, respectively corresponding to $N_\text{QR}=1$, 10 or 20 QR excitation pulses between two successive gate pulses.
As we reduce the repetition rate of the pulsed gate, we see a more than two-fold improvement of the interference visibility, going from $V_\text{HOM}=0.25\pm0.02$ for $N_\text{QR}=1$ to $V_\text{HOM}=0.59\pm0.02$ for $N_\text{QR}=20$.
This can be understood from the perturbation discussed in Fig. \ref{Figure2}(c,d): the gate pulse prepares the QD in a charged state, but it also creates additional free carriers in the QD wetting layer that may be captured by nearby traps, leading to the broadening of the emission line.
For $N_\text{QR}=1$, every photon is emitted a few nanoseconds after a strong gate pulse, experiencing a fluctuating charge environment, while for $N_\text{QR}=20$, most photons are emitted once the environment has relaxed~\cite{Thoma2016,Loredo2016,Wang2016}.

We note that for $N_\text{QR}=1$, as for the cw gate case, the HOM histogram shows no bunching effect. This indicates that the NR gate pulse is effectively resetting the charge configuration of the QD, so that no memory is carried from one gate period to the next.
For $N_\text{QR}>1$, in contrast, we observe a bunching behavior that affects the first $N_\text{QR}$ peaks. 
Unlike in usual HOM experiments, the source does not emit a stationary train of single photons but periodic bursts of $N_\text{QR}$ single-photon pulses. Two processes set the statistics of these bursts: (i) each gate pulse prepares the charged state of the QD with a probability $p_\mathrm{charge}$, otherwise the QD stays dark until the next gate pulse; (ii) each QR pulse removes the charge with a probability $p_\mathrm{loss}$, so the emission probability decreases along the burst as $(1-p_\mathrm{loss})^{n}$ after $n$ QR pulses. 
We developed an analytical model based on these two processes, where the QD charge state follows Markovian statistics.
The fit of the data using this model reproduces the bunching behavior of the side peaks \cite{SM}.
It yields a successful QD state preparation $p_\mathrm{charge}$ by the gate between 64\% and 75\%, and a per-pulse charge loss $p_\mathrm{loss}$ between 3\% and 8\%, comparable to the values extracted from the time-resolved experiments previously described.
%
We summarize the measured $V_\text{HOM}$ and the detected count rate for the pulsed gate in Figure \ref{Figure4}(e), as a function of $N_\text{QR}$. The gain in visibility comes at the cost of brightness: since each QR pulse removes the charge with a probability $p_\mathrm{loss}$, the count rate decreases with $N_\text{QR}$. The trade-off between brightness and indistinguishability is set by $p_\mathrm{loss}$, and can be relaxed by suppressing the excitation-induced charge loss.
For QDs with Auger rates as low as those reported in literature~\cite{kurzmann_auger_2016,Lochner2020,Mannel2023,Rimek2026}, $p_\mathrm{loss}$ would drop below $10^{-3}$, enabling bursts of thousands of photons with little loss of brightness.
The maximum brightness is in turn limited by the preparation probability $p_\mathrm{charge}$. 
The values obtained here are not expected to be a fundamental limit, as they may depend on the optical gate wavelength and the specific QD. Gating with carriers generated in the GaAs matrix, near its bandgap, could for instance improve the charge-state preparation.

\textit{Conclusion}---We have demonstrated that a pulsed optical gate prepares a charged state of a single QD that survives for microseconds, while its perturbation of the environment relaxes within tens of nanoseconds.
Separating the gate from the single-photon emission allows us to optimize the brightness and the single-photon purity independently, and to increase the two-photon interference visibility more than twofold.
The same pulse sequence also gives access to the charge dynamics, and can be used to investigate the processes, such as Auger recombination or photo-ionization, that limit the charge state lifetime and the photon coherence.
This all-optical charge control offers an alternative to diode structures in nanophotonic devices. It is particularly relevant for hybrid optomechanics, where the emitter is embedded in a free-standing mechanical resonator and where electrodes and doped layers can complicate the mechanical design and add optical and mechanical losses. More broadly, it could be applied to other solid-state emitters to prepare their charge state on the nanosecond timescale.

\begin{acknowledgments}

The authors acknowledge funding from: the Agence Nationale de la Recherche (SONATE, Grant No. ANR-23-CE47-0012-04; AQOUSTIQS, Grant No. ANR-24-CE30-2413-01; HYBRIDNET, Grant No. ANR-25-ERCS-0026), the Plan France 2030 (OQULUS, Grant No. ANR-22-PETQ-0013), the European Innovation Council Pathfinder program (QCEED, Grant No. 101185617). The authors thank Saptarshi Kotal, Alberto Artioli and Yann Genuist for their contribution to sample processing. Sample fabrication was carried out in the ``Plateforme Technologique Amont'' cleanroom.

\end{acknowledgments}


\section*{Data availability}

The data that support the findings of this study are available from the corresponding author upon reasonable request.

\bibliography{biblio_06octobre2025}

\end{document}